\documentclass[11pt,a4paper]{article}
\usepackage[margin=2.5cm]{geometry}
\usepackage{graphicx}
\usepackage{amsmath,amssymb}
\usepackage{mathrsfs}
\usepackage{cite}
\usepackage[colorlinks=true,allcolors=blue]{hyperref}
\newcommand{\arxiv}[2]{\href{https://arxiv.org/abs/#1}{arXiv:#1~[#2]}}

\begin{document}

\title{Black hole solution and its thermodynamic properties in $f(R)$ gravity with generalized entropy}

\author{Piyachat Panyasiripan\thanks{e-mail: piyachatp67@nu.ac.th}
\quad and \quad
Pitayuth Wongjun\thanks{e-mail: pitbaa@gmail.com}\\[0.6em]
\small\textit{The Institute for Fundamental Study, Naresuan University, Phitsanulok 65000, Thailand}}

\date{}

\maketitle

\begin{abstract}
We construct a static, spherically symmetric black hole in $f(R)$ gravity in which the derivative of the gravitational Lagrangian is fixed by a non-extensive entropy. Requiring the Wald entropy to reproduce the R\'enyi entropy at leading order gives $f_R=1+\alpha r^2$, with $\alpha=-\pi\lambda/2$ set by the R\'enyi parameter $\lambda$. For this choice the field equations reduce to a single linear equation for the radial metric function. We solve it exactly in closed integral form, with two integration constants, the mass and an effective cosmological constant. Taking the latter proportional to $\alpha$, the black hole reproduces the thermodynamics of the Schwarzschild black hole with R\'enyi entropy at first order in $\alpha$, which fixes the proportionality constant. We derive the exact Hawking temperature and obtain the entropy from the first law. The mass function satisfies the Smarr relation. Using the heat capacity and the free energy, we show that for both signs of $\alpha$ an unstable small black hole branch and a locally stable large black hole branch meet at a minimum temperature. For $\alpha>0$ the large black hole undergoes a Hawking--Page transition, whereas for $\alpha<0$ the free energy stays positive within the domain of the solution. We also compute the photon ring. The modification changes its size, while the Lyapunov exponent equals the orbital frequency, as in general relativity. Finally, we reconstruct $f(R)$ order by order and discuss the implications for the Wald entropy.
\end{abstract}

\section{Introduction}\label{sec:intro}

General relativity (GR) describes gravitational phenomena over a wide range of scales, from light bending and gravitational redshift to the dynamics of compact objects. Its first exact solution, found by Schwarzschild shortly after the field equations were proposed, describes a black hole: a region bounded by an event horizon from which neither matter nor light can escape. The discovery that black holes carry an entropy proportional to the horizon area  and radiate with the Hawking temperature \cite{Bekenstein1973,Hawking1975,Hawking1976,Bardeen1973} turned them into thermodynamic systems. Their equilibrium and stability can then be analysed with the standard tools of thermodynamics.

Modified theories of gravity provide a natural framework to go beyond GR. They are motivated by the problems of the standard cosmological model, such as the origin of dark energy and dark matter \cite{nojiri2007introduction,sotiriou2010f,DeFelice2010,nojiri2017modified,Clifton2012}. Among them, $f(R)$ gravity, in which the Einstein--Hilbert Lagrangian is replaced by a function of the Ricci scalar, is one of the simplest and most studied extensions \cite{sotiriou2010f,DeFelice2010}. Black hole solutions in $f(R)$ gravity depend on the form of $f(R)$. For constant curvature, Schwarzschild-like \cite{multamaki2006spherically}, Reissner--Nordstr\"om-like \cite{de2009black,moon2011f} and Kerr--Newman-like \cite{de2012black} solutions differ from those of GR only by a constant factor $f_R(R_0)$, which can be absorbed into Newton's constant. Solutions with non-constant curvature show genuine deviations from GR \cite{sebastiani2011static,nashed2020new}. Solutions involving perfect fluids describe matter distributions and their gravitational effects \cite{multamaki2006spherically}. The solution with Yang--Mills fields extend the study to non-Abelian interactions in black hole geometries  \cite{habib2012constant,de2009black}. Maxwell or nonlinear electromagnetic fields attempt to fill the vacuum partially by considering external electromagnetic
fields in $f(R)$ \cite{habib2012solutions}. Noether symmetries relate axially and spherically symmetric solutions \cite{capozziello2010axially}, and a correspondence exists between $f(R)$ gravity and Einstein gravity coupled to conformally invariant Maxwell fields \cite{hendi2010relation}.

Because the field equations of $f(R)$ gravity are of fourth order, exact solutions are difficult to obtain. A fruitful strategy, developed by Nashed and collaborators, is to specify the derivative $f_R\equiv df/dR$ as a function of the radial coordinate. One then solves the field equations for the metric and reconstructs $f(R)$ afterwards. With $f_R=1-\alpha/r^2$ and $f_R=1-\alpha/r^3$, neutral and charged black holes with softened curvature singularities were found \cite{nashed2021specific,nashed2023black}. With $f_R=1-\alpha/r^4$, an extension of the Schwarzschild solution and its thermodynamics were studied \cite{nashed2024extension}. In these works the form of $f_R$ is chosen for mathematical convenience rather than on physical grounds.

In this work we propose a physical motivation for $f_R$ based on non-extensive entropy. The Bekenstein--Hawking entropy scales with the area of the horizon rather than with the volume, so black holes are intrinsically non-extensive systems. This has motivated the use of non-additive entropies, such as the Tsallis entropy in black hole thermodynamics \cite{Tsallis1988,Tsallis2013, Chunaksorn2025,Chunaksorn2026}. In particular, the Tsallis entropy is non-additive and provides a generalized framework for statistical mechanics beyond the standard Boltzmann--Gibbs formalism  \cite{Biro2013}. It has been shown to stabilize the Schwarzschild black hole, with the non-extensive parameter playing the role of an effective cosmological constant \cite{Czinner:2015eyk,Czinner:2017tjq,Promsiri:2021hhv,Tannukij:2020njz,Nakarachinda:2021jxd,Nakarachinda:2022gsb,Elizalde2025}. In $f(R)$ gravity the black hole entropy is given by the Wald formula, $S_{\rm W}=\mathcal{A}f_R/4$ \cite{Wald1993,IyerWald1994,hammad2015f}. Requiring $S_{\rm W}$ to reproduce the R\'enyi entropy then fixes the radial dependence of $f_R$, and leads to $f_R=1+\alpha r^2$.

Our main results are as follows. For $f_R=1+\alpha r^2$ the field equations reduce to a linear second-order equation, which we solve exactly in closed integral form. The two integration constants are the mass $M$ and an effective cosmological constant $\Lambda_0$. Choosing $\Lambda_0\propto\alpha$ and requiring the thermodynamics to reproduce that of the R\'enyi--Schwarzschild black hole at first order in $\alpha$ fixes $\Lambda_0=5\alpha/2$. We derive the exact Hawking temperature, obtain the entropy from the first law, and verify the Smarr relation. We then analyse the local stability through the heat capacity and the global stability through the free energy. For this part we use both the small-$\alpha$ expansion and a numerical solution of the exact equations. Finally, we compute the photon ring as a possible observational signature, and discuss the reconstruction of $f(R)$ and its implications for the Wald entropy.

The paper is organised as follows. Section~\ref{sec:fR} summarises the field equations of $f(R)$ gravity. In Sect.~\ref{sec:solution} we construct the black hole solution, derive its Hawking temperature, fix the effective cosmological constant and describe the numerical solution. Section~\ref{sec:thermo} is devoted to the thermodynamics: the entropy, the Smarr relation, the local stability and the free energy. The photon ring is studied in Sect.~\ref{sec:photon}, and Sect.~\ref{sec:concl} contains our conclusions and a discussion of the form of $f(R)$. The components of the field equations are collected in Appendix~\ref{app:eqs}. We use units $G=c=\hbar=k_B=1$.

\section{Field equations of $f(R)$ gravity}\label{sec:fR}
Modified gravity is one of the theories in which the gravitational framework is generalized beyond General Relativity (GR). Such an approach allows one to investigate the issues in the current cosmological model. A simple extension is adding the higher-order invariants into the standard Einstein-Hilbert action, namely higher-order theories of gravity where the Lagrangian is a general function of the Ricci scalar, known as $f(R)$ gravity. In these theories, the Ricci scalar $R$ in the Einstein–Hilbert action is replaced by a general function $f(R)$. We consider the action \cite{sotiriou2010f,nojiri2017modified}
\begin{equation}
S=\frac{1}{2\kappa}\int d^4x\sqrt{-g}\,f(R)+S_M ,\label{ac}
\end{equation}
where $\kappa=8\pi G$ and $S_M$ is the matter action, which we set to zero in what follows. Varying with respect to the metric gives the vacuum field equations
\begin{equation}
R_{\mu\nu}f_R-\frac{1}{2}g_{\mu\nu}f(R)+\left(g_{\mu\nu}\Box-\nabla_\mu\nabla_\nu\right)f_R=0,\label{frf}
\end{equation}
where $f_R\equiv df/dR$ and $\Box=g^{\rho\sigma}\nabla_\rho\nabla_\sigma$. Their trace,
\begin{equation}
3\Box f_R+Rf_R-2f(R)=0,\label{tr}
\end{equation}
determines $f$ algebraically,
\begin{equation}
f(R)=\frac{1}{2}\left(3\Box f_R+Rf_R\right).\label{trace}
\end{equation}
Substituting Eq.~(\ref{trace}) into Eq.~(\ref{frf}) gives the traceless equations
\begin{equation}
R_{\mu\nu}f_R-\frac{1}{4}g_{\mu\nu}Rf_R+\frac{1}{4}g_{\mu\nu}\Box f_R-\nabla_\mu\nabla_\nu f_R=0,\label{f2}
\end{equation}
which contain only $f_R$ and the metric. In the approach followed here, $f_R$ is specified as a function of the radial coordinate and Eq.~(\ref{f2}) is solved for the metric; $f(R)$ is reconstructed afterwards from Eq.~(\ref{trace}).

We consider the static, spherically symmetric line element
\begin{equation}
ds^2=-A(r)\,dt^2+\frac{dr^2}{A_1(r)}+r^2\left(d\theta^2+\sin^2\theta\,d\phi^2\right),\label{dsn}
\end{equation}
with two independent metric functions $A(r)$ and $A_1(r)$. With $F(r)\equiv f_R$, the non-vanishing components of Eq.~(\ref{f2}) are given in Appendix~\ref{app:eqs}. We have checked that they are identically satisfied by the Schwarzschild solution, $F=1$ and $A=A_1=1-2M/r$.

\section{Black hole solution with $f_R=1+\alpha r^2$}\label{sec:solution}

\subsection{Motivation from the R\'enyi entropy}\label{sec:renyi}
The R\'enyi entropy of a black hole is defined as \cite{Biro2013,Czinner:2015eyk}
\begin{equation}
S_R=\frac{1}{\lambda}\ln\left(1+\lambda S_T\right),\label{SR}
\end{equation}
where the Tsallis entropy of the black hole is identified with the Bekenstein--Hawking entropy, $S_T=\pi r_h^2$, and $\lambda$ is the non-extensive parameter. For $|\lambda S_T|\ll1$,
\begin{equation}
S_R=S_T\left(1-\frac{\lambda}{2}S_T\right)+\mathcal{O}\big((\lambda S_T)^3\big).\label{SRexp}
\end{equation}
In $f(R)$ gravity the entropy of the horizon is given by the Wald formula \cite{Wald1993,IyerWald1994}, $S_{\rm W}=\mathcal{A}f_R/4$, with $\mathcal{A}=4\pi r_h^2$. The Wald entropy reproduces Eq.~(\ref{SRexp}) if
\begin{equation}
f_R=\frac{df(R(r))}{dR(r)}=1+\alpha r^2,\qquad \alpha=-\frac{\pi\lambda}{2},\label{fR2}
\end{equation}
so that
\begin{equation}
S_{\rm W}=\pi r_h^2\left(1+\alpha r_h^2\right).\label{Sfr}
\end{equation}
A positive R\'enyi parameter corresponds to $\alpha<0$. For $\alpha\to0$ one has $f(R)=R+{\rm const}$, so that the Schwarzschild or Schwarzschild--(A)dS solutions are recovered, depending on the integration constant.

\subsection{Reduction of the field equations}\label{sec:reduction}
Following Ref.~\cite{nashed2024extension}, we write the metric functions as
\begin{equation}
A=\left(1-\frac{2M}{r}\right)X(r)Y(r),\quad A_1=\left(1-\frac{2M}{r}\right)Y(r),\label{24}
\end{equation}
so that GR is recovered for $X=Y=1$. Inserting Eqs.~(\ref{fR2}) and (\ref{24}) into the field equations gives Eqs.~(\ref{p})--(\ref{y}) of Appendix~\ref{app:eqs}. The difference between the $(t,t)$ and $(r,r)$ components yields
\begin{equation}
\frac{(2M-r)\,Y\big[(1+2\alpha r^2)X'-2\alpha rX\big]}{r^2X}=0,
\end{equation}
whose solution is
\begin{equation}
X(r)=c_1\sqrt{1+2\alpha r^2}.\label{xx}
\end{equation}
We set $c_1=1$ by rescaling the time coordinate. With this $X$, all three remaining equations reduce to the same equation for $Y$, Eq.~(\ref{Yeq}). This equation becomes much simpler when written in terms of $A_1=(1-2M/r)Y$:
\begin{align}
0=\;&r^2(1+\alpha r^2)(1+2\alpha r^2)^2A_1''+\alpha r^3(1+2\alpha r^2)(5+7\alpha r^2)A_1'\nonumber\\
&-2(1+\alpha r^2)(1+4\alpha r^2+7\alpha^2r^4)A_1+2(1+\alpha r^2)(1+2\alpha r^2)^2 .\label{A1eq}
\end{align}
The parameter $M$ has dropped out, so it re-enters only as an integration constant. For $\alpha=0$, Eq.~(\ref{A1eq}) reduces to $r^2A_1''-2A_1+2=0$, whose general solution $A_1=1+c/r+d\,r^2$ is the Schwarzschild--(A)dS metric function. Equation~(\ref{A1eq}) depends on $\alpha$ and $r$ only through the combination $\alpha r^2$. The solutions for different values of $\alpha$ are therefore related by the rescaling $r\to r\sqrt{|\alpha|}$, $M\to M\sqrt{|\alpha|}$.

\subsection{Exact solution}\label{sec:exact}
By direct substitution one verifies that
\begin{equation}
y_1(r)=\frac{r^2}{\sqrt{1+2\alpha r^2}}
\end{equation}
solves the homogeneous part of Eq.~(\ref{A1eq}). Abel's identity gives the Wronskian, $W\propto\big[(1+\alpha r^2)(1+2\alpha r^2)^{3/4}\big]^{-1}$. A second homogeneous solution is then $y_2=y_1I(r)$, with
\begin{equation}
I'(r)=\frac{W}{y_1^2}=\frac{(1+2\alpha r^2)^{1/4}}{r^4(1+\alpha r^2)} .
\end{equation}
Writing $A_1=y_1\Phi$, variation of parameters gives $\Phi'=\big(c_b-K(r)\big)I'(r)$, with
\begin{equation}
K(r)=2\int_0^r(1+\alpha u^2)(1+2\alpha u^2)^{1/4}\,du .\label{K}
\end{equation}
The exact metric functions are therefore
\begin{align}
A_1(r)&=\frac{r^2}{\sqrt{1+2\alpha r^2}}\Bigg[c_a+\int^{r}\frac{\big(c_b-K(s)\big)(1+2\alpha s^2)^{1/4}}{s^4(1+\alpha s^2)}\,ds\Bigg],\label{A1ex}\\
A(r)&=\sqrt{1+2\alpha r^2}\;A_1(r).\label{Aex}
\end{align}
We have verified symbolically that Eq.~(\ref{A1ex}) satisfies Eq.~(\ref{A1eq}) identically. For $\alpha\to0$ one has $I=-1/(3r^3)$ and $K=2r$, so that $A_1\to1-c_b/(3r)+c_ar^2$. We therefore identify
\begin{equation}
c_b=6M,\qquad c_a=-\Lambda_0 ,
\end{equation}
where $M$ is the mass parameter and $\Lambda_0$ is an effective cosmological constant; the lower limit of the integral in Eq.~(\ref{A1ex}) is absorbed into $c_a$. For small $\alpha$ the integrals can be evaluated order by order. Fixing $c_a$ such that $\Lambda_0$ is the coefficient of $-r^2$ in $A_1$, we obtain
\begin{align}
A_1(r)={}&1-\frac{2M}{r}-\Lambda_0 r^2+\alpha\big(5Mr+\Lambda_0 r^4\big)\nonumber\\
&+\alpha^2\Big(\frac{3r^4}{5}-\frac{21Mr^3}{4}-\frac{3\Lambda_0 r^6}{2}\Big)+\mathcal{O}(\alpha^3).\label{A1s}
\end{align}

\subsection{Hawking temperature}\label{sec:temp}
The Hawking temperature is $T=\kappa/2\pi$, where the surface gravity is
\begin{equation}
\kappa=\frac{1}{2}\sqrt{\frac{A_1}{A}}\,\frac{dA}{dr}\bigg|_{r_h}=\frac{1}{2}\sqrt{A'(r_h)A_1'(r_h)},
\end{equation}
and the horizon radius $r_h$ is determined by $A_1(r_h)=0$. Since $A=\sqrt{1+2\alpha r^2}A_1$, the horizon is also a zero of $A$, and $A'(r_h)=\sqrt{1+2\alpha r_h^2}\,A_1'(r_h)$. With the exact solution, $A_1'(r_h)=y_1(r_h)\Phi'(r_h)$. The factor $\sqrt{1+2\alpha r^2}$ then cancels, and the exact Hawking temperature is
\begin{equation}
T=\frac{6M-K(r_h)}{4\pi r_h^2\,(1+\alpha r_h^2)},\label{Texact}
\end{equation}
where $K(r_h)=2r_h+\alpha r_h^3+\alpha^2r_h^5/20+\mathcal{O}(\alpha^3)$. The constant $\Lambda_0$ enters only through the relation between $M$ and $r_h$ given by the horizon condition.

\subsection{Effective cosmological constant}\label{sec:L0}
In the thermodynamics of black holes with R\'enyi entropy, the non-extensive parameter plays the role of an effective cosmological constant \cite{Czinner:2015eyk,Nakarachinda:2022gsb}. Since $\alpha$ is the only dimensionful parameter of the model, it is natural to take
\begin{equation}
\Lambda_0=\beta\,\alpha ,\label{L0k}
\end{equation}
with a dimensionless constant $\beta$. Solving $A_1(r_h)=0$ with Eq.~(\ref{A1s}) and inserting the result into Eq.~(\ref{Texact}) gives
\begin{align}
M(r_h)&=\frac{r_h}{2}+\Big(\frac{5}{4}-\frac{\beta}{2}\Big)\alpha r_h^3+\mathcal{O}(\alpha^2),\label{Mbeta}\\
T(r_h)&=\frac{1}{4\pi r_h}\left[1+\Big(\frac{11}{2}-3\beta\Big)\alpha r_h^2\right]+\mathcal{O}(\alpha^2).\label{Tbeta}
\end{align}
For the Schwarzschild black hole with R\'enyi entropy one has $M=r_h/2$, $S_R\simeq\pi r_h^2(1+\alpha r_h^2)$ and $T_R=(1+\pi\lambda r_h^2)/(4\pi r_h)=(1-2\alpha r_h^2)/(4\pi r_h)$. Both Eqs.~(\ref{Mbeta}) and (\ref{Tbeta}) reproduce these expressions for the single value
\begin{equation}
\beta=\frac{5}{2},\qquad \Lambda_0=\frac{5}{2}\alpha=-\frac{5\pi}{4}\lambda ,\label{k52}
\end{equation}
which we adopt in the rest of the paper. The metric functions then become
\begin{align}
A_1(r)={}&\left(1-\frac{2M}{r}\right)\left(1-\frac{5}{2}\alpha r^2\right)+\frac{\alpha^2r^3(62r-105M)}{20}+\mathcal{O}(\alpha^3),\label{A1k}\\
A(r)={}&1-\frac{2M}{r}+3\alpha r\Big(M-\frac{r}{2}\Big)
+\frac{\alpha^2r^3(15M+2r)}{20}+\mathcal{O}(\alpha^3),\label{Ak}
\end{align}
and the function $Y$ in Eq.~(\ref{24}) is $Y=1-\frac{5}{2}\alpha r^2+\mathcal{O}(\alpha^2)$. The horizon radius and the mass function are
\begin{equation}
r_h=2M-\frac{76}{5}\alpha^2M^5,\qquad
M=\frac{r_h}{2}\left(1+\frac{19}{40}\alpha^2r_h^4\right),\label{Mrh}
\end{equation}
up to $\mathcal{O}(\alpha^3)$, and the Hawking temperature (\ref{Texact}) becomes
\begin{equation}
T=\frac{1}{4\pi r_h}\left(1-2\alpha r_h^2+\frac{27}{8}\alpha^2r_h^4\right)+\mathcal{O}(\alpha^3).\label{Tk}
\end{equation}

The terms $-\frac{5}{2}\alpha r^2$ in $g^{rr}$ and $-\frac{3}{2}\alpha r^2$ in $g_{tt}$ act as a cosmological term. It is de Sitter-like for $\alpha>0$ ($\lambda<0$) and anti-de Sitter-like for $\alpha<0$ ($\lambda>0$).
\begin{itemize}
\item For $\alpha<0$, $X=\sqrt{1+2\alpha r^2}$ is real only for $r<1/\sqrt{2|\alpha|}$, so the solution describes a black hole only if $|\alpha|r_h^2<1/2$.
\item For $\alpha>0$ the exact solution has, in addition, an outer cosmological-type horizon. It is located at $\alpha r_c^2\simeq0.68$ for $M\to0$, moves outward as $M$ increases, and is absent for $M\sqrt{\alpha}\gtrsim0.57$.
\end{itemize}

\subsection{Numerical solution}\label{sec:numerics}
Several of the quantities discussed below are evaluated at $|\alpha|r_h^2=\mathcal{O}(10^{-1})$, where the small-$\alpha$ expansion is no longer reliable. We therefore also solve Eq.~(\ref{A1eq}) numerically. The procedure is as follows.
\begin{enumerate}
\item For given $\alpha$ and $M$, we take initial data for $A_1$ and $A_1'$ from the expansion (\ref{A1s}), extended to $\mathcal{O}(\alpha^3)$ and evaluated at a small radius $r_0=\min\big(M,0.05/\sqrt{|\alpha|}\big)$. There $|\alpha|r_0^2\le2.5\times10^{-3}$ and the truncation error is negligible. This fixes the integration constants of the exact solution to correspond to $M$ and $\Lambda_0=5\alpha/2$.
\item We integrate Eq.~(\ref{A1eq}) outward with an adaptive Runge--Kutta method, with relative tolerance $10^{-12}$. For $\alpha<0$ the integration stops just before the singular point $1+2\alpha r^2=0$.
\item The horizon is the first zero of $A_1$, found by root bracketing. The temperature follows from $T=\sqrt{1+2\alpha r_h^2}\,A_1'(r_h)/(4\pi)$.
\end{enumerate}
We have checked that the results do not change when $r_0$ is decreased further.

\begin{figure*}[t]
\centering
\includegraphics[width=\textwidth]{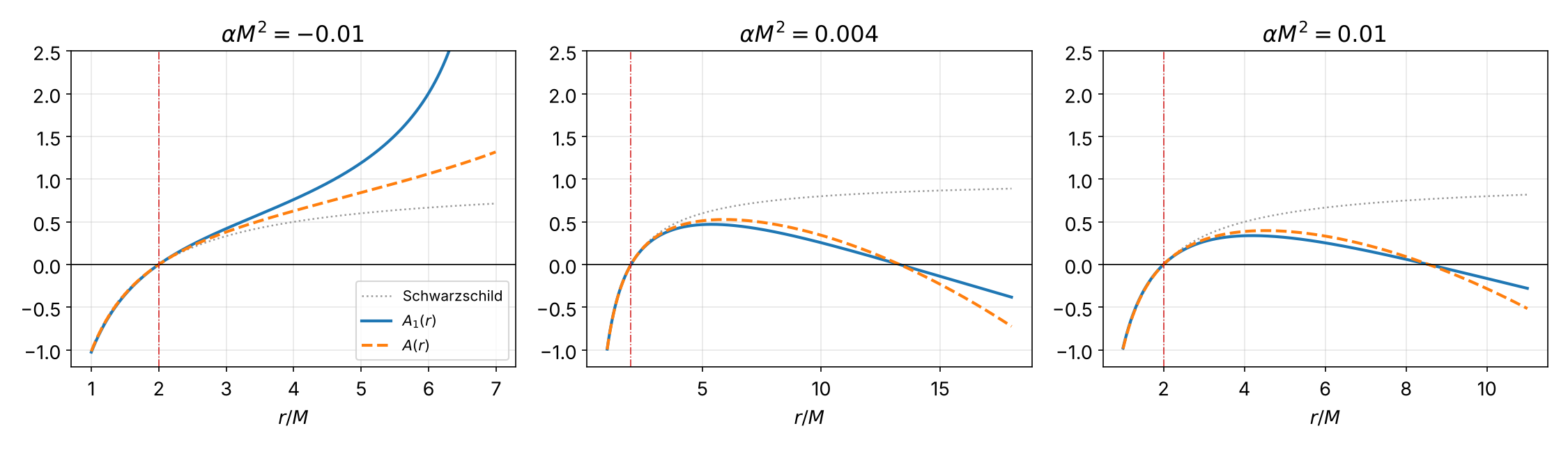}
\caption{Metric functions $A_1(r)$ (solid) and $A(r)$ (dashed) of the exact solution, obtained by integrating Eq.~(\ref{A1eq}) numerically with $\Lambda_0=5\alpha/2$, for $\alpha M^2=-0.01$, $0.004$ and $0.01$. The dotted curve is the Schwarzschild function $1-2M/r$ and the vertical line marks $r=2M$. For $\alpha<0$ the curves end at the edge $r=1/\sqrt{2|\alpha|}$ of the domain where $X$ is real; for $\alpha>0$ the outer horizon is visible.}
\label{metricfig}
\end{figure*}

The metric functions obtained in this way are shown in Fig.~\ref{metricfig} for $\alpha M^2=-0.01$, $0.004$ and $0.01$. Near the horizon they are very close to the Schwarzschild function. The horizon is located at $r_h\simeq2M$, shifted only by $-\frac{76}{5}\alpha^2M^5$ as in Eq.~(\ref{Mrh}); for example, $r_h\simeq1.9984M$ for $\alpha M^2=0.01$. Away from the horizon the cosmological term of Eqs.~(\ref{A1k}) and (\ref{Ak}) dominates, and the two signs of $\alpha$ behave differently.
\begin{itemize}
\item For $\alpha<0$ the metric functions increase with $r$, as for a Schwarzschild--AdS black hole. The function $A_1$ diverges as $r$ approaches the edge $r=1/\sqrt{2|\alpha|}$ ($r\simeq7.07M$ in Fig.~\ref{metricfig}), because $A_1\propto1/\sqrt{1+2\alpha r^2}$ there, while $g_{tt}=-A=-\sqrt{1+2\alpha r^2}\,A_1$ stays finite. Beyond this radius $X$ is not real, and the solution cannot be extended.
\item For $\alpha>0$ the metric functions first reach a maximum and then decrease, as in the Schwarzschild--de Sitter case. They vanish at an outer horizon, at $r_c\simeq13.3M$ for $\alpha M^2=0.004$ and $r_c\simeq8.56M$ for $\alpha M^2=0.01$, that is, at $\alpha r_c^2\simeq0.7$. Both functions vanish at the same radii, since $X>0$.
\end{itemize}
The difference between $g_{tt}$ and $g^{rr}$ is the factor $X$; it is negligible near the black hole horizon and becomes visible at $|\alpha|r^2=\mathcal{O}(10^{-1})$.

\begin{figure*}[t]
\centering
\includegraphics[width=0.9\textwidth]{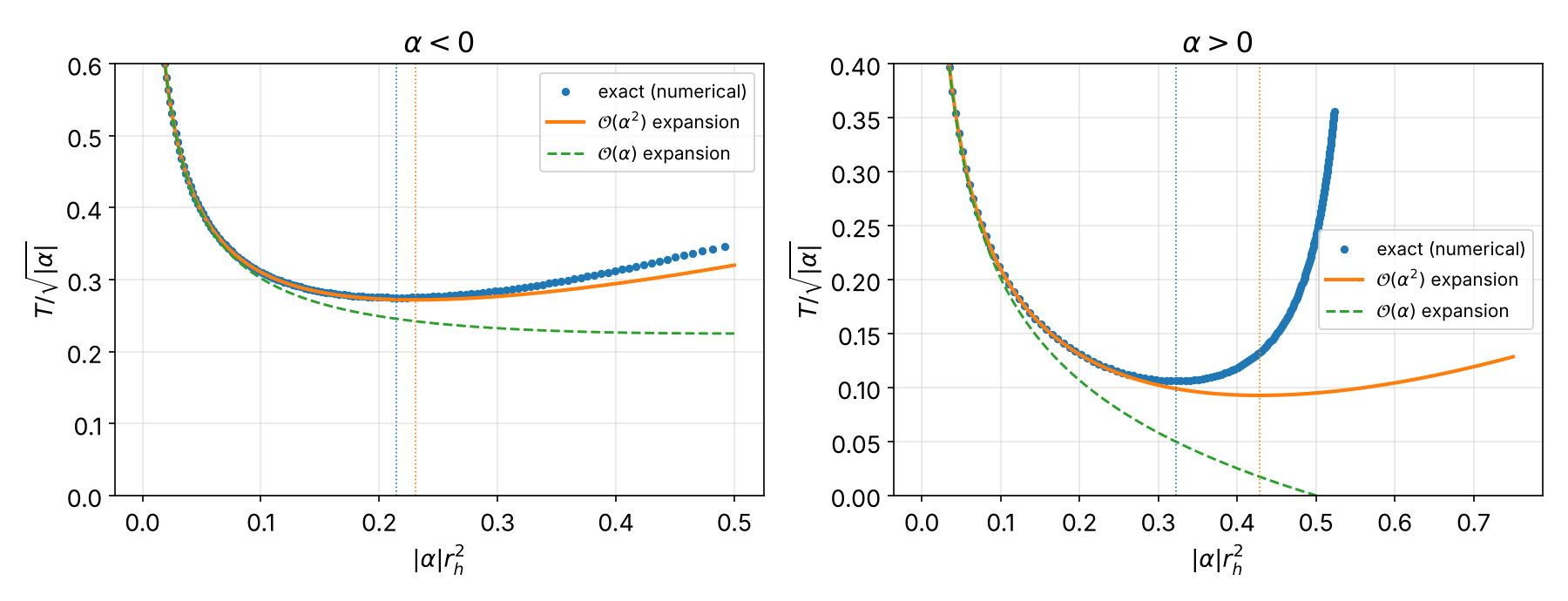}
\caption{Hawking temperature of the exact solution (dots), obtained by integrating Eq.~(\ref{A1eq}) numerically with $\Lambda_0=5\alpha/2$, compared with the second-order expression (\ref{Tk}) (solid) and the first-order expression (dashed). Left: $\alpha<0$; right: $\alpha>0$. Quantities are in units of $|\alpha|$. Vertical dotted lines mark the minima of the exact (blue) and second-order (orange) temperatures.}
\label{Texactfig}
\end{figure*}

Since Eq.~(\ref{A1eq}) depends only on $\alpha r^2$, we present the thermodynamic results in units of $|\alpha|$, which makes them universal. Figure~\ref{Texactfig} compares the exact Hawking temperature with the expansions at first and second order:
\begin{itemize}
\item For $|\alpha|r_h^2\lesssim0.15$ the second-order expression (\ref{Tk}) agrees with the exact temperature to better than $0.4\%$ for both signs of $\alpha$. The first-order expression deviates by up to $6\%$ ($\alpha<0$) and $10\%$ ($\alpha>0$).
\item The main qualitative feature is that the temperature is not monotonic. For both signs of $\alpha$ it decreases for small black holes, as in the Schwarzschild case, reaches a minimum, and increases for large black holes.
\item For $\alpha<0$ the minimum of the exact temperature is located at $|\alpha|r_h^2\simeq0.215$, with $T_{\rm min}\simeq0.275\sqrt{|\alpha|}$. Expression~(\ref{Tk}) gives $0.231$ and $0.272\sqrt{|\alpha|}$, so the expansion describes this case accurately up to the edge $|\alpha|r_h^2=1/2$.
\item For $\alpha>0$ the exact minimum is at $\alpha r_h^2\simeq0.32$, with $T_{\rm min}\simeq0.106\sqrt{\alpha}$. Expression~(\ref{Tk}) places it at $0.43$ with $0.093\sqrt{\alpha}$, so here the expansion is only qualitative.
\item Beyond the minimum, the exact temperature for $\alpha>0$ grows rapidly, while the horizon radius approaches $\alpha r_h^2\simeq0.54$ as $M$ increases.
\end{itemize}
As shown in Sect.~\ref{sec:thermo}, the minimum of the temperature controls the stability of the black hole.

\section{Thermodynamics and stability}\label{sec:thermo}

In this section we use the mass function (\ref{Mrh}) and the Hawking temperature (\ref{Tk}), both up to second order in $\alpha$. For the free energy we use the exact solution of Sect.~\ref{sec:numerics}.

\subsection{Entropy from the first law}\label{sec:entropy}
Using the first law $dM=T\,dS$ with Eqs.~(\ref{Mrh}) and (\ref{Tk}), the entropy is
\begin{equation}
S=\int\frac{1}{T}\frac{dM}{dr_h}\,dr_h=\pi r_h^2\left(1+\alpha r_h^2+\alpha^2r_h^4\right)+\mathcal{O}(\alpha^3),\label{SK}
\end{equation}
where the integration constant is fixed by $S(0)=0$. This agrees with the Wald entropy (\ref{Sfr}) and with the R\'enyi entropy, $S_R=\pi r_h^2(1+\alpha r_h^2+\frac{4}{3}\alpha^2r_h^4)+\mathcal{O}(\alpha^3)$, at first order in $\alpha$. At this order, therefore, the Hawking temperature, the mass and the Wald entropy satisfy the first law, and the black hole reproduces the thermodynamics of the Schwarzschild black hole with R\'enyi entropy, as required by Eq.~(\ref{k52}).

The entropies differ at second order, $S-S_{\rm W}=\pi\alpha^2r_h^6$. Equivalently, if the Wald entropy is used with the mass (\ref{Mrh}), the first-law temperature
\begin{equation}
T_{\rm W}=\frac{dM/dr_h}{dS_{\rm W}/dr_h}=\frac{1}{4\pi r_h}\left(1-2\alpha r_h^2+\frac{51}{8}\alpha^2r_h^4\right)
\end{equation}
differs from the Hawking temperature by $T_{\rm W}-T=3\alpha^2r_h^3/(4\pi)+\mathcal{O}(\alpha^3)$, independently of $\beta$; the constant $\beta$ affects this difference only from third order onwards. To keep the description consistent with the Hawking temperature, we use the entropy obtained from the first law in what follows. The origin of the second-order difference is discussed in Sect.~\ref{sec:concl}.

\subsection{Euler relation and Smarr formula}\label{sec:smarr}
Inverting Eq.~(\ref{SK}), $r_h^2=\frac{S}{\pi}\big(1-\frac{\alpha S}{\pi}+\frac{\alpha^2S^2}{\pi^2}\big)$, the mass becomes
\begin{equation}
M(S,\alpha)=\frac{1}{2}\sqrt{\frac{S}{\pi}}\left[1-\frac{\alpha S}{2\pi}+\frac{17}{20}\Big(\frac{\alpha S}{\pi}\Big)^2\right].\label{MS}
\end{equation}
Under the scaling $S\to\ell S$, $\alpha\to\ell^{-1}\alpha$ (which leaves $\alpha S$ invariant), one has $M\to\ell^{1/2}M$. The mass is therefore a homogeneous function of degree $1/2$, and Euler's theorem gives
\begin{equation}
\frac{1}{2}M=S\frac{\partial M}{\partial S}-\alpha\frac{\partial M}{\partial\alpha} .
\end{equation}
Treating $\alpha$ as a thermodynamic variable, the first law and the Smarr formula read
\begin{equation}
dM=T\,dS+\Psi\,d\alpha,\qquad M=2TS-2\Psi\alpha,\label{sm}
\end{equation}
with
\begin{align}
T&=\frac{\partial M}{\partial S}=\frac{1}{4\sqrt{\pi S}}\left[1-\frac{3}{2}\frac{\alpha S}{\pi}+\frac{17}{4}\Big(\frac{\alpha S}{\pi}\Big)^2\right],\label{TPsi}\\
\Psi&=\frac{\partial M}{\partial\alpha}=-\frac{1}{4}\Big(\frac{S}{\pi}\Big)^{3/2}\left(1-\frac{17}{5}\frac{\alpha S}{\pi}\right).
\end{align}
The temperature (\ref{TPsi}) coincides with the Hawking temperature (\ref{Tk}) expressed in terms of $S$. Since $\Lambda_0=5\alpha/2$, varying $\alpha$ also varies the effective cosmological constant. The term $\Psi\,d\alpha$ therefore plays the role of the $V\,dP$ term of the extended phase space \cite{Kastor2009}.

\subsection{Local stability: heat capacity}\label{sec:heat}
Local thermodynamic stability requires a positive heat capacity, $C=T\,(\partial S/\partial T)_\alpha>0$. A divergence of $C$ accompanied by a change of sign signals a change in the stability of the system. Since $M$, $T$ and $S$ are explicit functions of $r_h$, it is convenient to write $C=T\,(dS/dr_h)/(dT/dr_h)$. With Eqs.~(\ref{Tk}) and (\ref{SK}) and $x\equiv\alpha r_h^2$,
\begin{equation}
C=-\frac{2\pi r_h^2\left(8-16x+27x^2\right)\left(1+2x+3x^2\right)}{8+16x-81x^2} ,\label{C}
\end{equation}
which reduces to the Schwarzschild result $C=-2S$ for $\alpha=0$. The factors in the numerator are positive for all $x$. The sign of $C$ is therefore fixed by the denominator, which changes sign at the minimum of the temperature:
\begin{equation}
x_\pm=\frac{8\pm2\sqrt{178}}{81},\qquad x_-\simeq-0.23,\qquad x_+\simeq0.43 .\label{xpm}
\end{equation}

\paragraph{$\alpha<0$ (positive R\'enyi parameter).}
Small black holes, with $|\alpha|r_h^2<|x_-|$, have $C<0$ and are unstable. At $|\alpha|r_h^2=|x_-|$ the heat capacity diverges and changes sign. Black holes with
\begin{equation}
0.23\lesssim|\alpha|r_h^2<\frac{1}{2}
\end{equation}
are locally stable; the upper bound is the edge of the domain of the solution. This is the same behaviour as for the Schwarzschild black hole with R\'enyi entropy, which is stabilised by a positive $\lambda$ in the same way as a Schwarzschild--AdS black hole \cite{czinner2016renyi,nakarachinda2025thermodynamics}. For the exact solution the transition is at $|\alpha|r_h^2\simeq0.215$ (Fig.~\ref{Texactfig}).

\paragraph{$\alpha>0$ (negative R\'enyi parameter).}
The heat capacity changes sign at $\alpha r_h^2=x_+\simeq0.43$, which corresponds to $S_+\simeq2.17/\alpha$. Large black holes beyond this point are locally stable, and there is no upper bound from the domain of the solution. Since $x_+$ lies outside the range of validity of the expansion, the location of the transition should be taken from the exact solution. For any family of solutions along which $M$ increases with $r_h$, one has $C=dM/dT=(dM/dr_h)/(dT/dr_h)$, so the sign of $C$ is fixed by $dT/dr_h$, independently of the truncation of the entropy. The exact temperature in Fig.~\ref{Texactfig} then shows that the transition occurs at $\alpha r_h^2\simeq0.32$. At that point the outer horizon is at $\alpha r_c^2\simeq1.4$.

\begin{figure*}[t]
\centering
\includegraphics[width=0.9\textwidth]{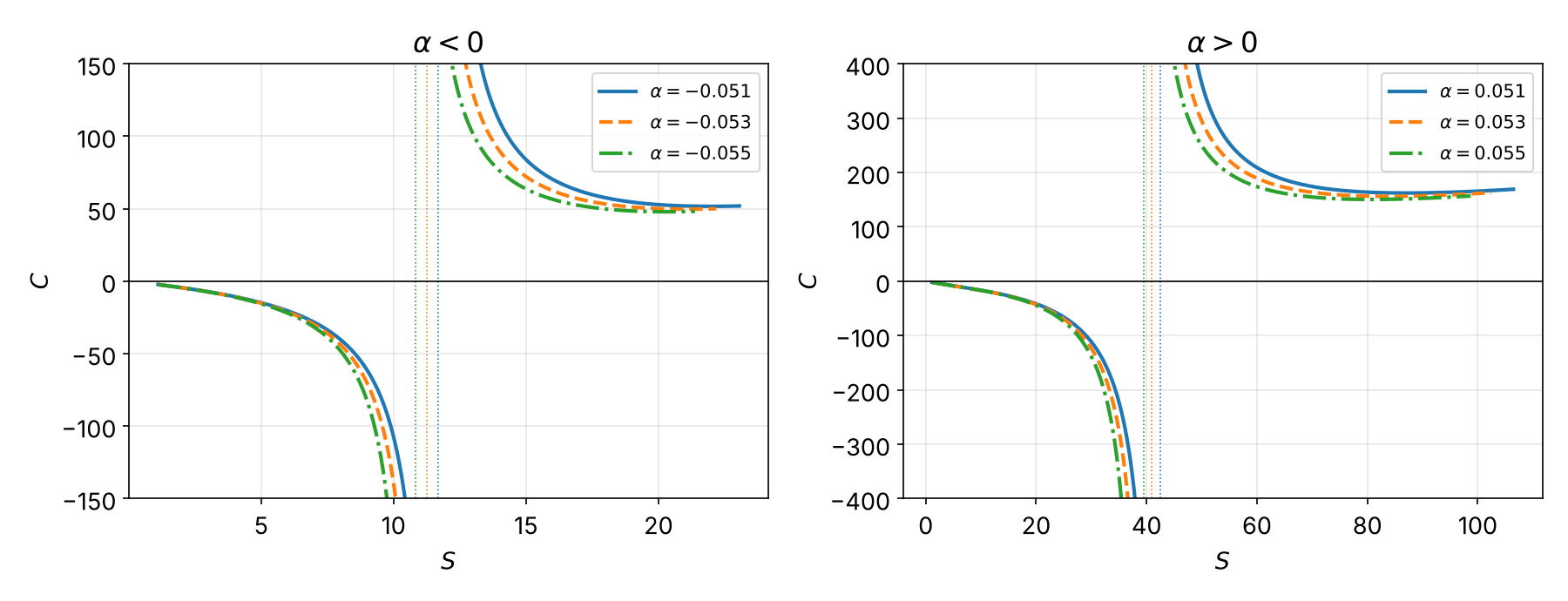}
\caption{Heat capacity (\ref{C}) as a function of the entropy for $\alpha<0$ (left, up to the edge $|\alpha|r_h^2=1/2$) and $\alpha>0$ (right, up to $\alpha r_h^2=0.75$). Vertical dotted lines mark the entropy at which $C$ diverges and changes sign.}
\label{HC}
\end{figure*}

The heat capacity (\ref{C}) is shown in Fig.~\ref{HC} for $|\alpha|=0.051$--$0.055$. Non-extensivity of either sign therefore provides a branch of locally stable large black holes.

\subsection{Free energy and global stability}\label{sec:free}
Global stability is determined by the free energy
\begin{equation}
F=M-TS .
\end{equation}
Among the phases available at a given temperature, the one with the lowest free energy is thermodynamically preferred. Here the competing phases are the black hole branches and thermal radiation without a black hole, for which $F=0$. A black hole is globally stable if it is locally stable and its free energy is lower than that of every other phase, in particular $F<0$. Since varying $\alpha$ also varies $\Lambda_0$, $F$ can be regarded as the Gibbs free energy of the extended phase space, with
\begin{equation}
dF=-S\,dT+\Psi\,d\alpha ,\qquad S=-\left(\frac{\partial F}{\partial T}\right)_\alpha .\label{dF}
\end{equation}

Inserting Eqs.~(\ref{Mrh}), (\ref{Tk}) and (\ref{SK}) and truncating at second order gives
\begin{equation}
F=\frac{r_h}{4}\left(1+\alpha r_h^2-\frac{57}{40}\alpha^2r_h^4\right)+\mathcal{O}(\alpha^3),\label{Free}
\end{equation}
which reduces to the Schwarzschild result $F=r_h/4$ for $\alpha=0$. The positivity of the entropy requires $(\partial F/\partial T)_\alpha<0$ along every branch. The truncated expression (\ref{Free}), however, satisfies Eq.~(\ref{dF}) only up to a third-order remainder,
\begin{equation}
\frac{dF}{dr_h}+S\frac{dT}{dr_h}=\frac{\alpha^3r_h^6}{32}\left(65+81\alpha r_h^2\right).
\end{equation}
Near the minimum of the temperature, where $dT/dr_h\to0$, this remainder dominates and produces $dF/dT>0$, that is, a negative entropy. This occurs for $0.43\lesssim\alpha r_h^2\lesssim0.64$ ($\alpha>0$) and for $0.220\lesssim|\alpha|r_h^2\lesssim0.231$ ($\alpha<0$). It is an artefact of the truncation.

\begin{figure*}[t]
\centering
\includegraphics[width=\textwidth]{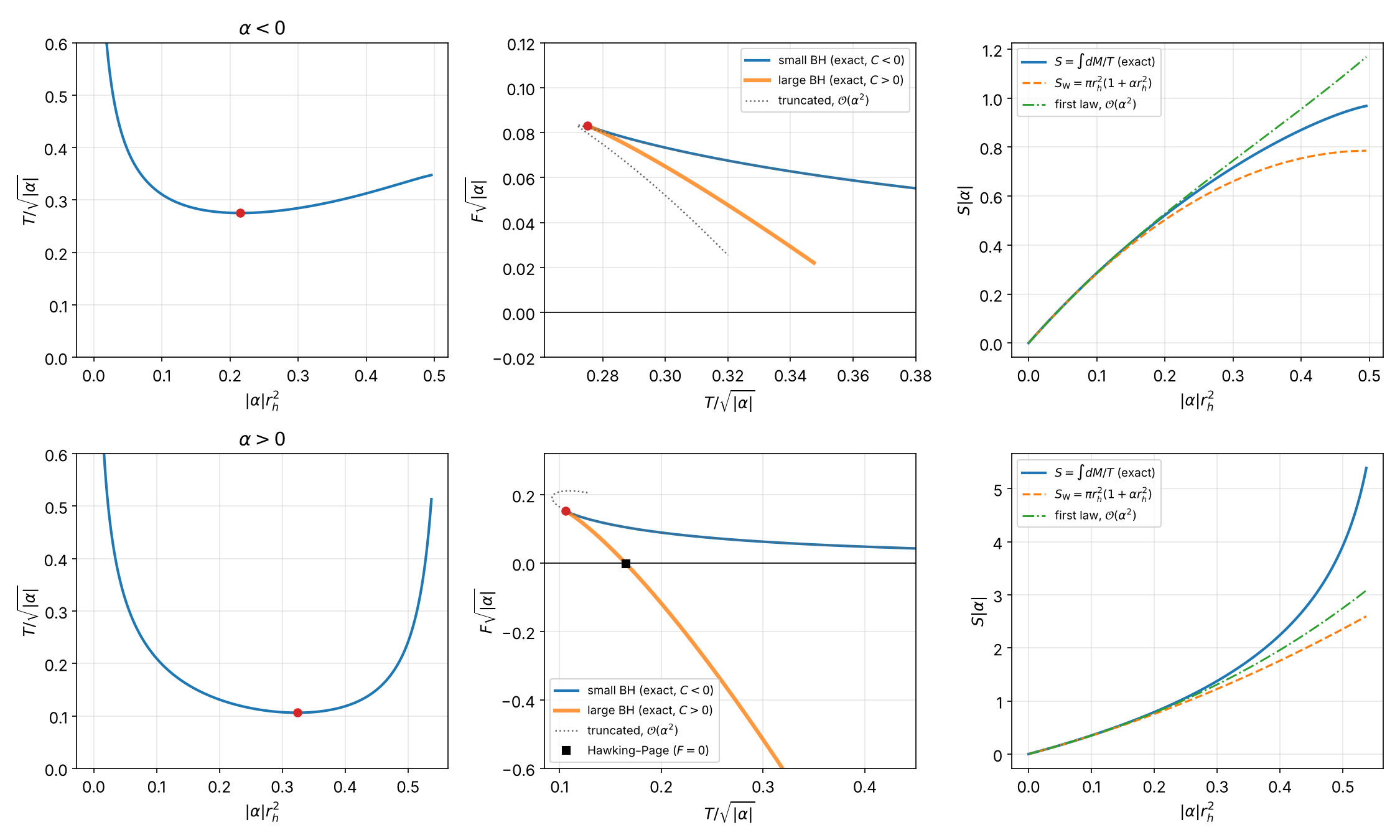}
\caption{Thermodynamics of the exact solution in units of $|\alpha|$, for $\alpha<0$ (upper panels) and $\alpha>0$ (lower panels). Left: Hawking temperature; the dot marks $T_{\rm min}$. Middle: free energy (\ref{SFexact}) for the small (thin) and large (thick) black hole branches. The dotted curve is the truncated expression (\ref{Free}), whose positive slope near the cusp would imply a negative entropy, and the square marks the Hawking--Page point. Right: the entropy $S=\int dM/T$ of the exact solution compared with the Wald entropy (\ref{Sfr}) and with Eq.~(\ref{SK}).}
\label{FreeE}
\end{figure*}

To obtain a free energy consistent with the positivity of the entropy, we use the exact solution of Sect.~\ref{sec:numerics} and define
\begin{equation}
S=\int_0^{M}\frac{dM'}{T},\qquad F=M-TS ,\label{SFexact}
\end{equation}
without further truncation. Since $T>0$ and $dM/dr_h>0$ along the whole family, $S$ is positive and increases monotonically with $r_h$. By construction $dF=-S\,dT$; numerically $|dF/dT+S|/S\sim10^{-6}$ away from the cusp. The exact entropy agrees with the Wald entropy to within $2.5\%$ for $|\alpha|r_h^2\le0.15$. At the minimum of the temperature it exceeds $S_{\rm W}$ by $4\%$ ($\alpha<0$) and $15\%$ ($\alpha>0$). The results are shown in Fig.~\ref{FreeE}.

\paragraph{$\alpha<0$.}
The minimum temperature and the corresponding entropy and free energy are
\begin{align}
T_{\rm min}&\simeq0.275\sqrt{|\alpha|}\simeq0.345\sqrt{\lambda},\nonumber\\
S(T_{\rm min})&\simeq\frac{0.55}{|\alpha|},\qquad F(T_{\rm min})\simeq\frac{0.083}{\sqrt{|\alpha|}} .
\end{align}
For $T<T_{\rm min}$ there is no black hole. For $T>T_{\rm min}$ two branches exist: small black holes with $C<0$ and large black holes with $C>0$. They meet at a cusp in the $F$--$T$ plane, and both have negative slope, $dF/dT=-S$. The large black hole has the larger entropy, so its free energy decreases faster. At any $T>T_{\rm min}$ it therefore has the lower free energy, and it is the preferred black hole phase. Along this branch $F$ decreases but remains positive up to the edge of the domain, where $F\simeq0.02/\sqrt{|\alpha|}$ and $T\simeq0.35\sqrt{|\alpha|}$. Extrapolating, $F$ would vanish only at $|\alpha|r_h^2\simeq0.57$, beyond the edge. The large black hole is therefore locally stable but only metastable with respect to thermal radiation. Within the domain of the solution there is no Hawking--Page transition \cite{HawkingPage1983}.

\paragraph{$\alpha>0$.}
The minimum temperature and the corresponding quantities are
\begin{align}
T_{\rm min}&\simeq0.106\sqrt{\alpha},\nonumber\\
S(T_{\rm min})&\simeq\frac{1.55}{\alpha},\qquad F(T_{\rm min})\simeq\frac{0.152}{\sqrt{\alpha}} ,
\end{align}
reached at $\alpha r_h^2\simeq0.32$. Again an unstable small branch and a locally stable large branch exist above $T_{\rm min}$, and the large black hole has the lower free energy. In this case there is no edge, and along the large black hole branch $F$ becomes negative at
\begin{align}
&\alpha r_h^2\simeq0.46,\qquad M\sqrt{\alpha}\simeq0.52,\qquad S_{\rm HP}\simeq\frac{3.1}{\alpha},\nonumber\\
&T_{\rm HP}\simeq0.165\sqrt{\alpha}\simeq1.56\,T_{\rm min} .
\end{align}
The phase structure is that of a Hawking--Page transition \cite{HawkingPage1983}:
\begin{itemize}
\item For $T<T_{\rm min}$ only thermal radiation exists.
\item For $T_{\rm min}<T<T_{\rm HP}$ the large black hole is locally stable but metastable, since thermal radiation has lower free energy.
\item For $T>T_{\rm HP}$ the large black hole is the globally stable phase.
\end{itemize}
The transition occurs well inside the outer horizon, which is then at $\alpha r_c^2\simeq15$. We have not included the thermodynamics of the outer horizon in $F$.

\section{Photon ring and observational signatures}\label{sec:photon}

\begin{figure*}[t]
\centering
\includegraphics[width=0.9\textwidth]{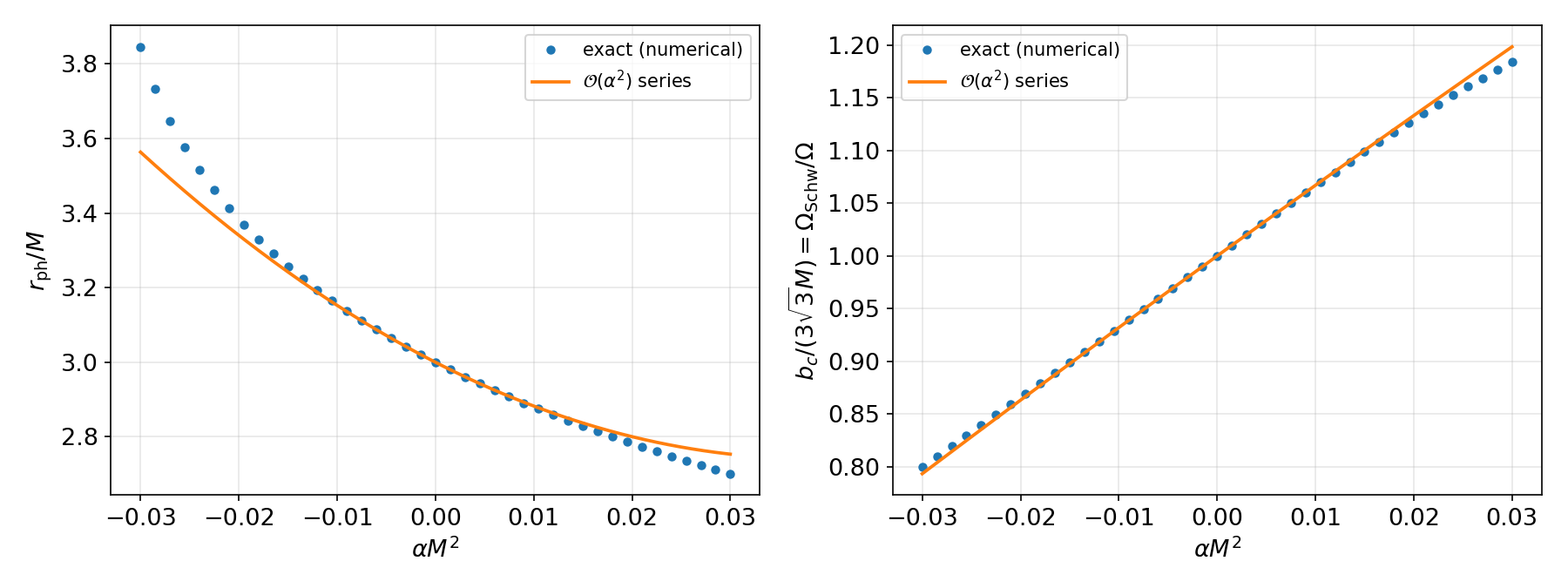}
\caption{Photon-sphere radius (left) and critical impact parameter (right) as functions of $\alpha M^2$. Dots: exact solution; lines: the expansions (\ref{rph}) and (\ref{bc}).}
\label{photonfig}
\end{figure*}

The modification of gravity can be probed through the photon ring, which determines the size of the black hole shadow observed by the Event Horizon Telescope (EHT) \cite{EHTSgrA6,Psaltis2020}. For null geodesics in the equatorial plane of the metric (\ref{dsn}), the conserved energy and angular momentum are $E=A\,\dot t$ and $L=r^2\dot\phi$, and
\begin{equation}
\dot r^2=A_1\left(\frac{E^2}{A}-\frac{L^2}{r^2}\right)=\frac{A_1}{A}\left(E^2-V_{\rm eff}\right),\quad V_{\rm eff}=\frac{L^2A}{r^2}.
\end{equation}
The photon sphere is located at the maximum of $V_{\rm eff}$, $(A/r^2)'=0$, and depends only on $g_{tt}$. Using Eq.~(\ref{Ak}),
\begin{equation}
r_{\rm ph}=3M-\frac{27}{2}\alpha M^3+\frac{7047}{40}\alpha^2M^5+\mathcal{O}(\alpha^3),\label{rph}
\end{equation}
and the critical impact parameter $b_c=r_{\rm ph}/\sqrt{A(r_{\rm ph})}$ is
\begin{equation}
b_c=3\sqrt{3}M\left(1+\frac{27}{4}\alpha M^2-\frac{729}{160}\alpha^2M^4\right)+\mathcal{O}(\alpha^3).\label{bc}
\end{equation}
A positive (negative) $\alpha$ enlarges (shrinks) the photon ring with respect to the Schwarzschild value $3\sqrt3M$. Figure~\ref{photonfig} compares these expansions with the exact solution.

The angular frequency of the photon orbit and its Lyapunov exponent are
\begin{equation}
\Omega=\frac{\sqrt{A}}{r}\bigg|_{r_{\rm ph}}=\frac{1}{b_c},\qquad
\lambda_{\rm L}=\sqrt{\frac{A_1\big(2A-r^2A''\big)}{2r^2}}\,\bigg|_{r_{\rm ph}} .
\end{equation}
The Lyapunov exponent controls the relative brightness of the successive sub-rings, which are demagnified by a factor $e^{-\pi\lambda_{\rm L}/\Omega}$ per half orbit \cite{Johnson2020}. Together with $\Omega$ it also determines the eikonal quasinormal modes, $\omega=\Omega(\ell+\frac12)-i(n+\frac12)\lambda_{\rm L}$ \cite{Cardoso2009}. For our solution we find
\begin{align}
\lambda_{\rm L}=\Omega={}&\frac{1}{3\sqrt3M}\left(1-\frac{27}{4}\alpha M^2+\frac{8019}{160}\alpha^2M^4\right)\nonumber\\
&+\mathcal{O}(\alpha^3).
\end{align}
The equality $\lambda_{\rm L}=\Omega$ holds analytically up to $\mathcal{O}(\alpha^3)$ and, within the numerical accuracy, for the exact solution. It is the same relation as for the Schwarzschild and Schwarzschild--(A)dS black holes. Consequently, the demagnification factor $e^{-\pi}$ of the sub-rings and the quality factor of the eikonal quasinormal modes are the same as in GR. The difference between $g_{tt}$ and $g^{rr}$ does not show up in these ratios, and the signature of the modification is carried by the overall scale of the ring, Eq.~(\ref{bc}).

To compare with observations, the observer must be specified, because the spacetime is not asymptotically flat. For a static observer at radius $r_O$, the angular radius of the shadow is given by $\sin\theta_{\rm sh}=b_c\sqrt{A(r_O)}/r_O$. For $M\ll r_O$ and $|\alpha|r_O^2\ll1$, the fractional deviation from the Schwarzschild shadow is
\begin{equation}
\delta\equiv\frac{\theta_{\rm sh}\,r_O}{3\sqrt3M}-1\simeq\frac{27}{4}\alpha M^2+\frac{3}{2}\alpha Mr_O-\frac{3}{4}\alpha r_O^2-\frac{M}{r_O},\label{delta}
\end{equation}
where the last term is the usual finite-distance correction of GR. As for the Schwarzschild--de Sitter black hole \cite{Perlick2018}, the dependence on $\alpha$ is dominated by the observer term $-\frac34\alpha r_O^2$. The EHT measurements of the shadows of M87$^*$ and Sgr~A$^*$ agree with the Schwarzschild value at the level of roughly ten per cent \cite{Psaltis2020,EHTSgrA6}. Requiring $|\delta|\lesssim0.1$ with $r_O\simeq D$, the distance to the source, gives $|\alpha|\lesssim0.1/D^2$. For a universal $\alpha$, the near-horizon correction is then $\frac{27}{4}|\alpha|M^2\lesssim(M/D)^2\sim10^{-22}$ for Sgr~A$^*$, whose angular gravitational radius is $M/D\approx5\,\mu$as, so it is unobservable. A measurable effect on the ring scale, $|\alpha|M^2\sim10^{-2}$, would require the $\alpha r^2$ terms to be confined to the vicinity of the black hole, for instance if the solution is matched to a different exterior spacetime at $r\ll D$. In that case $b_c$, $\Omega$ and the eikonal quasinormal frequencies all shift by the common factor in Eq.~(\ref{bc}), while their ratios remain as in GR. For observers comoving with a cosmological expansion, the observer term in Eq.~(\ref{delta}) is modified \cite{Perlick2018}.

\section{Conclusions}\label{sec:concl}

We have constructed a static, spherically symmetric black hole in $f(R)$ gravity in which $f_R=1+\alpha r^2$ is fixed by requiring the Wald entropy to reproduce the R\'enyi entropy, with $\alpha=-\pi\lambda/2$. With the ansatz $A=(1-2M/r)XY$ and $A_1=(1-2M/r)Y$, the field equations give $X=\sqrt{1+2\alpha r^2}$. The remaining equation, written for $A_1$, is linear and independent of $M$, and we solved it exactly in closed integral form. The two integration constants are the mass and an effective cosmological constant $\Lambda_0$. We derived the exact Hawking temperature. Motivated by the role of the R\'enyi parameter as an effective cosmological constant, we took $\Lambda_0\propto\alpha$. Requiring the black hole to reproduce the thermodynamics of the R\'enyi--Schwarzschild black hole at first order in $\alpha$ fixes $\Lambda_0=5\alpha/2=-5\pi\lambda/4$. With this choice $Y=1-\frac52\alpha r^2+\mathcal{O}(\alpha^2)$, and the horizon remains at $r_h=2M$ up to second-order corrections.

The thermodynamics was analysed with the mass function and the Hawking temperature up to second order in $\alpha$, and with the exact solution obtained numerically. The main results are:
\begin{itemize}
\item The entropy obtained from the first law agrees with the Wald entropy at first order. The mass is a homogeneous function of degree $1/2$ in $(S,\alpha^{-1})$ and satisfies the Smarr formula $M=2TS-2\Psi\alpha$.
\item The heat capacity shows that, for both signs of $\alpha$, small black holes are unstable, while large black holes are locally stable beyond the minimum of the temperature. This minimum lies at $|\alpha|r_h^2\simeq0.215$ for $\alpha<0$ and at $\alpha r_h^2\simeq0.32$ for $\alpha>0$, according to the exact solution.
\item We required the entropy $S=-(\partial F/\partial T)_\alpha$ to be positive and computed the free energy from the exact solution. The large black hole always has a lower free energy than the small one. For $\alpha<0$ the free energy remains positive within the domain of the solution, so the large black hole is at most metastable with respect to thermal radiation. For $\alpha>0$ a Hawking--Page transition occurs at $T_{\rm HP}\simeq0.165\sqrt{\alpha}$, above which the large black hole is globally stable.
\item The photon ring is shifted, $b_c=3\sqrt3M(1+\frac{27}{4}\alpha M^2)$, while the Lyapunov exponent equals the orbital frequency, as in GR. For a universal $\alpha$, EHT observations imply $|\alpha|\lesssim0.1/D^2$.
\end{itemize}

\paragraph{On the form of $f(R)$ and the Wald entropy.}
In this construction $f_R$ is specified as a function of $r$, while $f(R)$ is reconstructed from the trace equation (\ref{trace}) evaluated on the solution. With Eqs.~(\ref{A1k}) and (\ref{Ak}) we find
\begin{align}
R(r)={}&24\alpha\Big(1-\frac{M}{r}\Big)+9\alpha^2r(4M-5r)\nonumber\\
&+\frac{3}{5}\alpha^3r^3(172r-205M)+\mathcal{O}(\alpha^4),\\
f(r)={}&3\alpha\Big(7-\frac{8M}{r}\Big)+15\alpha^2r(4M-3r)\nonumber\\
&+\frac{3}{10}\alpha^3r^3(269r-370M)+\mathcal{O}(\alpha^4).
\end{align}
These satisfy $df/dr=f_R\,dR/dr$, as required by the Bianchi identity. The pair $\{R(r),f(r)\}$ defines $f(R)$ only parametrically. Since the exact $R(r)$ involves the non-elementary integrals of Eq.~(\ref{A1ex}), $r(R)$ cannot be obtained in closed form, and the exact $f(R)$ cannot be written explicitly. Keeping $R/\alpha$ fixed, it can be constructed order by order,
\begin{equation}
f(R)=R-3\alpha+\frac{576\,\alpha^3M^2}{24\alpha-R}+\cdots,\label{fRapprox}
\end{equation}
with $f_R=1+576\alpha^3M^2/(24\alpha-R)^2+\cdots=1+\alpha r^2+\cdots$. We note three features of this result.
\begin{itemize}
\item At first order the theory is GR with an effective cosmological constant, $f=R-2\Lambda_{\rm eff}$ with $\Lambda_{\rm eff}=3\alpha/2$. This is consistent with the interpretation of the R\'enyi parameter as an effective cosmological constant.
\item The non-trivial part of $f(R)$, of order $\alpha^3M^2$, depends explicitly on the mass parameter. This is a known feature of reconstructing $f(R)$ from an assumed $f_R(r)$: black holes with different masses solve slightly different theories.
\item The expansion breaks down as $R\to24\alpha$, that is, as $r\to\infty$, in agreement with the limited domain of the perturbative description.
\end{itemize}

These features have direct consequences for the entropy. The Wald entropy $S_{\rm W}=\mathcal{A}f_R/4$ is explicit as a function of $r_h$ only because $f_R$ was chosen as a function of $r$. As a function of the curvature at the horizon, $f_R(R_h)$ is known only approximately, through Eq.~(\ref{fRapprox}). Moreover, the Iyer--Wald derivation of the first law, $\delta M=T\delta S_{\rm W}$, assumes that the Lagrangian is kept fixed while the black hole parameters are varied \cite{Wald1993,IyerWald1994}. Here varying $M$ also varies $f(R)$, starting at relative order $\alpha^2$. This is precisely the order at which the entropy obtained from the first law departs from the Wald entropy, $S-S_{\rm W}=\pi\alpha^2r_h^6$. The Wald entropy can therefore be used consistently only at first order in $\alpha$, where it coincides with the first-law entropy and with the R\'enyi entropy. Beyond this order, the thermodynamic entropy has to be defined through the first law, or the variation of the $M$-dependent couplings must be included as additional work terms. A fully consistent treatment would require specifying $f(R)$ first, for example Eq.~(\ref{fRapprox}) with $M$ replaced by a fixed coupling, and then solving for the metric. We leave this, together with the thermodynamics of the outer horizon for $\alpha>0$, for future work.

\section*{Acknowledgements}
This research was supported by the NSRF through the Program Management Unit for Human Resources \& Institutional 
Development, Research and Innovation under grant number B39G690007.

\appendix
\section{Components of the field equations}\label{app:eqs}

For the metric (\ref{dsn}) and $F\equiv f_R(r)$, with primes denoting $d/dr$, the non-vanishing mixed components $E^\mu{}_\nu$ of Eq.~(\ref{f2}) are as follows.

\noindent The $(t,t)$ component:
\begin{align}
0=\frac{1}{8A^2r^2}\Big[&FA'^2A_1r^2-FAA'A_1'r^2-2FAA_1A''r^2\nonumber\\
&-4FrAA_1A'+4FrA^2A_1'-4FA^2\nonumber\\
&+4FA^2A_1-3Ar^2F'A_1A'+2A^2r^2F''A_1\nonumber\\
&+A^2r^2F'A_1'+4A^2rF'A_1\Big].\label{tt}
\end{align}
The $(r,r)$ component:
\begin{align}
0=\frac{1}{8A^2r^2}\Big[&FA'^2A_1r^2-2FAA_1A''r^2-FAA'A_1'r^2\nonumber\\
&-4FrA^2A_1'+4FrAA_1A'-4FA^2\nonumber\\
&+4FA^2A_1+Ar^2F'A_1A'-6A^2r^2F''A_1\nonumber\\
&-3A^2r^2F'A_1'+4A^2rF'A_1\Big].\label{rr}
\end{align}
The $(\theta,\theta)$ and $(\phi,\phi)$ components:
\begin{align}
0=-\frac{1}{8A^2r^2}\Big[&-4FA^2+4FA^2A_1-FAA'A_1'r^2\nonumber\\
&-2FAA_1A''r^2+FA'^2A_1r^2\nonumber\\
&-Ar^2F'A_1A'-2A^2r^2F''A_1\nonumber\\
&-A^2r^2F'A_1'+4A^2rF'A_1\Big].\label{hh}
\end{align}
The trace equation (\ref{trace}) reads
\begin{align}
0=\frac{1}{2A^2r^2}\Big[&3Ar^2F'A_1A'+6A^2r^2F''A_1\nonumber\\
&+3A^2r^2F'A_1'+12A^2rF'A_1\nonumber\\
&-FAA'A_1'r^2-2FAA_1A''r^2\nonumber\\
&+FA'^2A_1r^2-4FrAA_1A'-4FrA^2A_1'\nonumber\\
&+4FA^2-4FA^2A_1-4fA^2r^2\Big].\label{trr}
\end{align}

With $F=1+\alpha r^2$ and the ansatz (\ref{24}), the components (\ref{tt}), (\ref{rr}) and (\ref{hh}) become, respectively,
\begin{align}
0=\frac{1}{8r^2X^2}\Big\{&r(r-2M)(1+\alpha r^2)YX'^2\nonumber\\
&+X\Big[3(2M-r)r(1+\alpha r^2)X'Y'\nonumber\\
&+2Y\big((M-2r+(7M-5r)\alpha r^2)X'\nonumber\\
&+(2M-r)r(1+\alpha r^2)X''\big)\Big]\nonumber\\
&-2X^2\Big[2(-1+8M\alpha r-4\alpha r^2)Y\nonumber\\
&+2(2M+\alpha r^3)Y'\nonumber\\
&+(1+\alpha r^2)\big(2+r(r-2M)Y''\big)\Big]\Big\},\label{p}
\end{align}
\begin{align}
0=\frac{1}{8r^2X^2}\Big\{&r(r-2M)(1+\alpha r^2)YX'^2\nonumber\\
&+X\Big[\big(2(-7M+2r+3\alpha r^2(r-3M))Y\nonumber\\
&+3(2M-r)r(1+\alpha r^2)Y'\big)X'\nonumber\\
&+2(2M-r)r(1+\alpha r^2)YX''\Big]\nonumber\\
&+2X^2\Big[2Y-2(2M+\alpha r^3)Y'\nonumber\\
&-(1+\alpha r^2)\big(2+r(r-2M)Y''\big)\Big]\Big\},\label{r}
\end{align}
\begin{align}
0=\frac{1}{8r^2X^2}\Big\{&(2M-r)r(1+\alpha r^2)YX'^2\nonumber\\
&+X\Big[2(3M+\alpha r^2(M+r))X'Y\nonumber\\
&+3r(r-2M)(1+\alpha r^2)X'Y'\nonumber\\
&+2r(r-2M)(1+\alpha r^2)X''Y\Big]\nonumber\\
&+2X^2\Big[2(-1+4M\alpha r-2\alpha r^2)Y\nonumber\\
&+2(2M+\alpha r^3)Y'\nonumber\\
&+(1+\alpha r^2)\big(2+r(r-2M)Y''\big)\Big]\Big\}.\label{y}
\end{align}
With $X=\sqrt{1+2\alpha r^2}$, these three equations reduce to
\begin{align}
0={}&2\Big[1+\alpha r\Big(5r+\alpha r^3(11+7\alpha r^2)\nonumber\\
&\qquad-M\big(5+\alpha r^2(23+20\alpha r^2)\big)\Big)\Big]Y\nonumber\\
&+(1+2\alpha r^2)\Big[\big(-4M-\alpha r^2(2M+5r)\nonumber\\
&\qquad+(6M-7r)\alpha^2r^4\big)Y'\nonumber\\
&-(1+\alpha r^2)(1+2\alpha r^2)\big(2+r(r-2M)Y''\big)\Big],\label{Yeq}
\end{align}
which is equivalent to Eq.~(\ref{A1eq}).



\begin{thebibliography}{99}

\bibitem{Bekenstein1973}
J.D. Bekenstein, Phys. Rev. D \textbf{7}, 2333--2346 (1973).

\bibitem{Hawking1975}
S.W. Hawking, Commun. Math. Phys. \textbf{43}, 199--220 (1975).

\bibitem{Hawking1976}
S. W. Hawking,
Phys. Rev. D \textbf{13}, 191 (1976),

\bibitem{Bardeen1973}
J. M. Bardeen, B. Carter, and S. W. Hawking,
Commun. Math. Phys. \textbf{31}, 161--170 (1973),

\bibitem{nojiri2007introduction}
S. Nojiri, S.D. Odintsov, Int. J. Geom. Methods Mod. Phys. \textbf{4}, 115--146 (2007),
\arxiv{hep-th/0601213}{hep-th}.

\bibitem{sotiriou2010f}
T.P. Sotiriou, V. Faraoni, Rev. Mod. Phys. \textbf{82}, 451--497 (2010),
\arxiv{0805.1726}{gr-qc}.

\bibitem{DeFelice2010}
A. De Felice, S. Tsujikawa, Living Rev. Relativ. \textbf{13}, 3 (2010),
\arxiv{1002.4928}{gr-qc}.

\bibitem{nojiri2017modified}
S. Nojiri, S.D. Odintsov, V.K. Oikonomou, Phys. Rep. \textbf{692}, 1--104 (2017),
\arxiv{1705.11098}{gr-qc}.

\bibitem{Clifton2012}
T. Clifton, P. G. Ferreira, A. Padilla, and C. Skordis,
Phys. Rep. \textbf{513}, 1--189 (2012),
\arxiv{1106.2476}{astro-ph.CO}.

\bibitem{multamaki2006spherically}
T. Multam\"aki, I. Vilja, Phys. Rev. D \textbf{74}, 064022 (2006),
\arxiv{astro-ph/0606373}{astro-ph}.

\bibitem{de2009black}
A. de la Cruz-Dombriz, A. Dobado, A.L. Maroto, Phys. Rev. D \textbf{80}, 124011 (2009),
\arxiv{0907.3872}{gr-qc}.
[Erratum: Phys. Rev. D \textbf{83}, 029903 (2011)].

\bibitem{moon2011f}
T. Moon, Y.S. Myung, E.J. Son, Gen. Relativ. Gravit. \textbf{43}, 3079--3098 (2011),
\arxiv{1101.1153}{gr-qc}.

\bibitem{de2012black}
A. de la Cruz-Dombriz, D. S\'aez-G\'omez, Entropy \textbf{14}, 1717 (2012),
\arxiv{1207.2663}{gr-qc}.

\bibitem{sebastiani2011static}
L. Sebastiani, S. Zerbini, Eur. Phys. J. C \textbf{71}, 1591 (2011),
\arxiv{1012.5230}{gr-qc}.

\bibitem{nashed2020new}
G.G.L. Nashed, E.N. Saridakis, Phys. Rev. D \textbf{102}, 124072 (2020),
\arxiv{2010.10422}{gr-qc}.

\bibitem{habib2012constant}
S.H. Mazharimousavi, M. Halilsoy, T. Tahamtan,
Eur. Phys. J. C \textbf{72}, 1958 (2012),
\arxiv{1109.3655}{gr-qc}.

\bibitem{habib2012solutions}
S.H. Mazharimousavi, M. Halilsoy, T. Tahamtan,
Eur. Phys. J. C \textbf{72}, 1851 (2012),
\arxiv{1110.5085}{gr-qc}.

\bibitem{capozziello2010axially}
S. Capozziello, M. De Laurentis, A. Stabile,
Class. Quantum Grav. \textbf{27}, 165008 (2010),
\arxiv{0912.5286}{gr-qc}.

\bibitem{hendi2010relation}
S.H. Hendi, Phys. Lett. B \textbf{690}, 220--223 (2010),
\arxiv{0907.2520}{gr-qc}.

\bibitem{nashed2021specific}
G.G.L. Nashed, S. Nojiri, Phys. Rev. D \textbf{104}, 124054 (2021),
\arxiv{2103.02382}{gr-qc}.

\bibitem{nashed2023black}
G.G.L. Nashed, S. Nojiri, Fortschr. Phys. \textbf{71}, 2200091 (2023),
\arxiv{2206.04836}{gr-qc}.

\bibitem{nashed2024extension}
G.G.L. Nashed, Eur. Phys. J. C \textbf{84}, 5 (2024).

\bibitem{Czinner:2015eyk}
V. G. Czinner and H. Iguchi,
Phys. Lett. B \textbf{752}, 306--310 (2016),
\arxiv{1511.06963}{gr-qc}.


\bibitem{Tsallis1988}
C. Tsallis,
J. Stat. Phys. \textbf{52}, 479--487 (1988)

\bibitem{Tsallis2013}
C. Tsallis, L.J.L. Cirto, Eur. Phys. J. C \textbf{73}, 2487 (2013),
\arxiv{1202.2154}{cond-mat.stat-mech}.

\bibitem{Chunaksorn2025}
P. Chunaksorn, R. Nakarachinda, and P. Wongjun,
Eur. Phys. J. C \textbf{85}, 532 (2025),
\arxiv{2502.02522}{gr-qc}.

\bibitem{Chunaksorn2026}
P. Chunaksorn, R. Nakarachinda, and P. Wongjun,
Class. Quantum Grav. \textbf{43}, 185019 (2026),
\arxiv{2605.02429}{gr-qc}.

\bibitem{Biro2013}
T.S. Bir\'o, V.G. Czinner, Phys. Lett. B \textbf{726}, 861--865 (2013),
\arxiv{1309.4261}{gr-qc}.


\bibitem{Czinner:2015eyk}
V.~G.~Czinner and H.~Iguchi,
Phys. Lett. B \textbf{752} (2016), 306-310
doi:10.1016/j.physletb.2015.11.061
[arXiv:1511.06963 [gr-qc]].

\bibitem{Czinner:2017tjq}
V.~G.~Czinner and H.~Iguchi,
Eur. Phys. J. C \textbf{77} (2017) no.12, 892
doi:10.1140/epjc/s10052-017-5453-x
[arXiv:1702.05341 [gr-qc]].

\bibitem{Promsiri:2021hhv}
C.~Promsiri, E.~Hirunsirisawat and W.~Liewrian,
Phys. Rev. D \textbf{104} (2021) no.6, 064004
doi:10.1103/PhysRevD.104.064004
[arXiv:2106.02406 [hep-th]].

\bibitem{Tannukij:2020njz}
L.~Tannukij, P.~Wongjun, E.~Hirunsirisawat, T.~Deesuwan and C.~Promsiri,
Eur. Phys. J. Plus \textbf{135} (2020) no.6, 500
doi:10.1140/epjp/s13360-020-00517-2
[arXiv:2002.00377 [gr-qc]].

\bibitem{Nakarachinda:2021jxd}
R.~Nakarachinda, E.~Hirunsirisawat, L.~Tannukij and P.~Wongjun,
Phys. Rev. D \textbf{104} (2021) no.6, 064003
doi:10.1103/PhysRevD.104.064003
[arXiv:2106.02838 [gr-qc]].

\bibitem{Nakarachinda:2022gsb}
R. Nakarachinda, C. Promsiri, L. Tannukij, and P. Wongjun,
Nucl. Phys. B \textbf{1011}, 116796 (2025),
\arxiv{2211.05989}{gr-qc}.




\bibitem{Elizalde2025}
E. Elizalde, S. Nojiri, and S. D. Odintsov,
Universe \textbf{11}, 60 (2025),
\arxiv{2502.05801}{gr-qc}.



\bibitem{Wald1993}
R.M. Wald, Phys. Rev. D \textbf{48}, R3427--R3431 (1993),
\arxiv{gr-qc/9307038}{gr-qc}.

\bibitem{IyerWald1994}
V. Iyer, R.M. Wald, Phys. Rev. D \textbf{50}, 846--864 (1994),
\arxiv{gr-qc/9403028}{gr-qc}.

\bibitem{hammad2015f}
F. Hammad, Phys. Rev. D \textbf{92}, 044004 (2015).

\bibitem{Kastor2009}
D. Kastor, S. Ray, J. Traschen, Class. Quantum Grav. \textbf{26}, 195011 (2009),
\arxiv{0904.2765}{hep-th}.

\bibitem{HawkingPage1983}
S.W. Hawking, D.N. Page, Commun. Math. Phys. \textbf{87}, 577--588 (1983).

\bibitem{EHTSgrA6}
Event Horizon Telescope Collaboration, Astrophys. J. Lett. \textbf{930}, L17 (2022), \arxiv{2311.09484}{astro-ph.HE}

\bibitem{Psaltis2020}
D. Psaltis et al. (EHT Collaboration), Phys. Rev. Lett. \textbf{125}, 141104 (2020),
\arxiv{2010.01055}{gr-qc}.

\bibitem{Johnson2020}
M.D. Johnson et al., Sci. Adv. \textbf{6}, eaaz1310 (2020),
\arxiv{1907.04329}{astro-ph.IM}.

\bibitem{Cardoso2009}
V. Cardoso, A.S. Miranda, E. Berti, H. Witek, V.T. Zanchin,
Phys. Rev. D \textbf{79}, 064016 (2009),
\arxiv{0812.1806}{hep-th}.

\bibitem{Perlick2018}
V. Perlick, O.Yu. Tsupko, G.S. Bisnovatyi-Kogan,
Phys. Rev. D \textbf{97}, 104062 (2018),
\arxiv{1804.04898}{gr-qc}.

\end{thebibliography}
\end{document}